 \documentclass[final,5p,times,twocolumn]{elsarticle}

\usepackage{amssymb}
\usepackage{lipsum}
\usepackage{amsthm}

\journal{Physics Letters B}

\begin{document}

\begin{frontmatter}



\title{New Insights Into Flow–Momentum Correlations in p+p Collisions by Characterising  Correlation Distribution}

\author[agh]{Tomasz Bold}
\affiliation[agh]{organization={AGH University of Krakow},
            addressline={Mickewicza 30},
            city={Krakow},
            postcode={30-059},
            state={},
            country={Poland}}

\begin{abstract}
Correlations between anisotropic flow observables and event-wise mean transverse momentum provide important constraints on the fluctuating initial geometry and the subsequent collective evolution of relativistic heavy-ion collisions. Building upon covariance-based analyzes of these correlations, we introduce a novel and sensitive approach in which the uncorrelated component is removed and residual structure is studied via profile moments. The proposed method provides a compact representation of multidimensional correlation structures and allows for the quantification of leading and subleading dynamical components beyond conventional integrated observables.
The method is applied to simulations of pp collisions generated with the PYTHIA and EPOS models.  Correlations between a parameter quantifying azimuthal alignment of the final-state particles and mean transverse momentum are studied. We investigate the dependence of the characteristics on collision centrality, quantified by multiplicity in the forward direction,  and compare the structures predicted by the two models. In the proposed approach, it is becoming evident that the correlation can change sign at lower multiplicity in simulations that do not involve the creation of a collective intermediate system. 
A comparison of the profile moments revealed substantial differences between the models. The method was also evaluated in a semi-realistic experimental setup, where its performance demonstrated robustness to imperfect charged-particle reconstruction.
The approach introduces a new tool for studying the interplay between any per-event quantities that escape simple correlation estimation using covariance and related coefficients. 
\end{abstract}




\end{frontmatter}




\section{Introduction}
\label{introduction}

Relativistic heavy-ion collisions exhibit substantial event-by-event fluctuations originating from the geometry of the initial state and the stochastic nature of particle production. These fluctuations manifest themselves in both anisotropic flow observables $v_n$ and global event properties, such as the mean transverse momentum $[p_T]$. Correlations between these quantities provide access to the coupling between the initial geometry, radial expansion, and final-state collective dynamics~\cite{Giacalone:2020dln,Bozek:2020drh, SCHUKRAFT2013394}.

Beyond constraining hydrodynamic evolution, mixed flow-momentum observables have emerged as probes of nuclear structure. In particular, studies of ultra-central Xe+Xe~\cite{ATLAS:2022dov} and U+U~\cite{STARUU} and Au+Au~\cite{bally2023shape, jia2024imaging} collisions have shown enhanced sensitivity to nuclear deformation, making these observables complementary to traditional flow harmonics.

In small collision systems, the same observable was proposed for studying saturation effects in high multiplicity pp collisions~\cite{Giacalone:2020byk}. Within saturation-based descriptions, the correlation between elliptic flow and mean transverse momentum is connected to fluctuations of the gluon saturation scale. Calculations have predicted characteristic centrality-dependent behavior, including a possible change of sign of the correlation coefficient, providing a novel discriminator between competing descriptions of collectivity in small systems. 

Interestingly, non-hydrodynamic event generators can reproduce these nontrivial flow-momentum correlations despite lacking a collectively expanding medium. Studies with PYTHIA have demonstrated that mechanisms such as multiparton interactions and color reconnection may generate correlation patterns qualitatively resembling collective effects~\cite{Lim:2021auv}. The so called non-flow can contribute or even mimick the desired signal~\cite{Zhang:2021phk}.  This observation highlights the need for more differential analyzes capable of disentangling the underlying dynamical origins of the observed correlations.

The existing approach generally characterizes flow-momentum correlations through integrated covariance measures or otherwise normalized correlation coefficients~\cite{Bozek:2016yoj}. While such observables efficiently quantify the overall strength of a linear correlation, they provide limited information about the detailed structure of the underlying  distribution. Different physical mechanisms may therefore produce similar integrated coefficients while differing in higher-order features of the correlation pattern, or the linear correlation may be absent while the higher-order components can still be present.

To address this limitation, we propose an approach that examines the correlation distribution in detail, enabling the identification of higher-order models while retaining high sensitivity to the simplest correlation component. 

Because the extracted characteristics depend on the final-state particle multiplicity, they cannot be directly related to initial-state physical quantities such as eccentricity and energy density. Nevertheless, they provide a useful tool for comparing correlations across models and between model predictions and experimental data.

The remainder of this paper is organized as follows. Section~\ref{sec:toy} illustrates the method using a synthetic example based on a toy model. Section~\ref{sec:observables} introduces the observables of interest. Section~\ref{sec:results} applies the method to p+p collisions simulated with two event generators, neither of which models the evolution of the quark–gluon plasma (QGP). Section~\ref{sec:summary} summarizes the results.

\section{Correlation Density and Covariance} 
\label{sec:toy}
\begin{figure}[!htb]
    \centering
    \includegraphics[width=0.8\columnwidth]{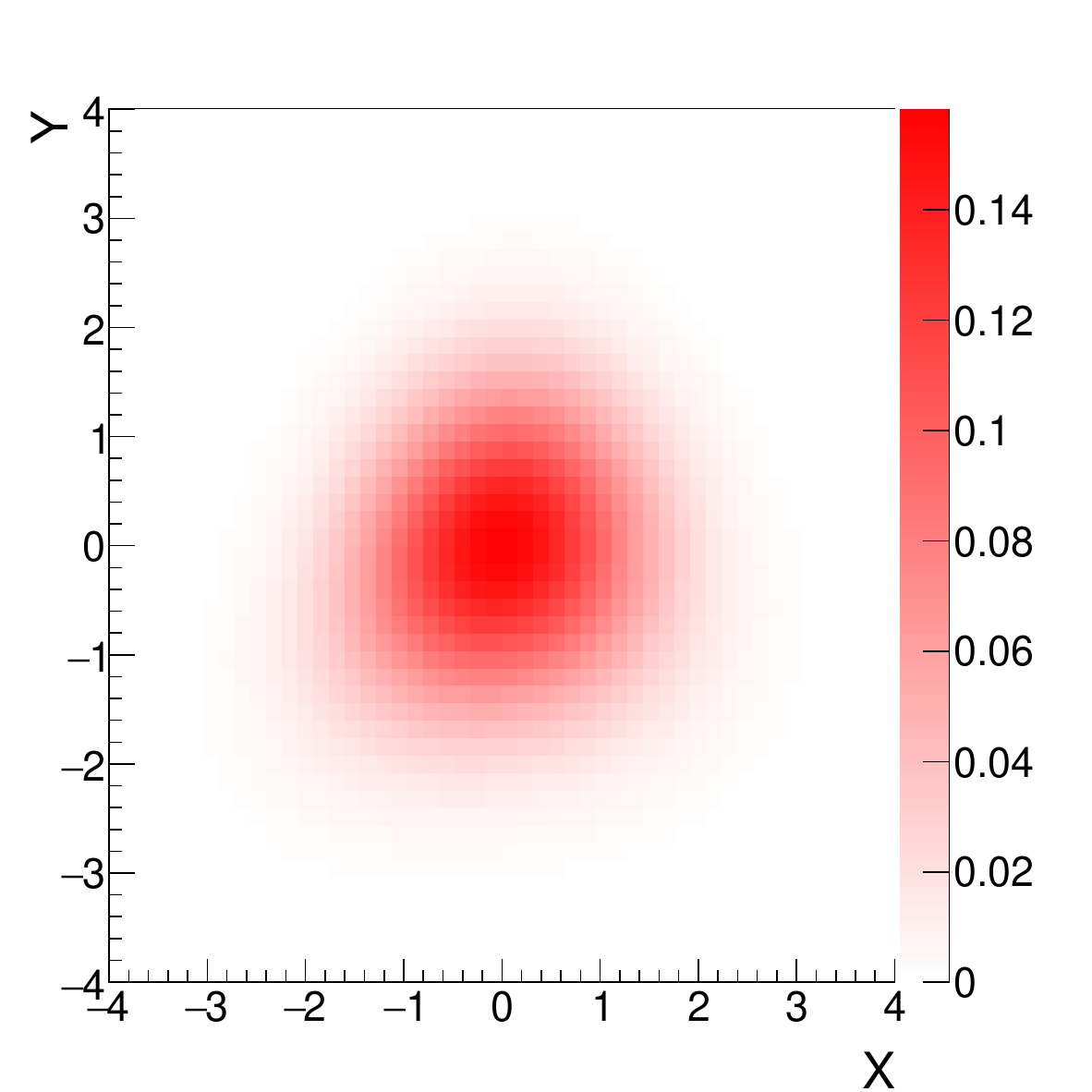}
    \includegraphics[width=0.8\columnwidth]{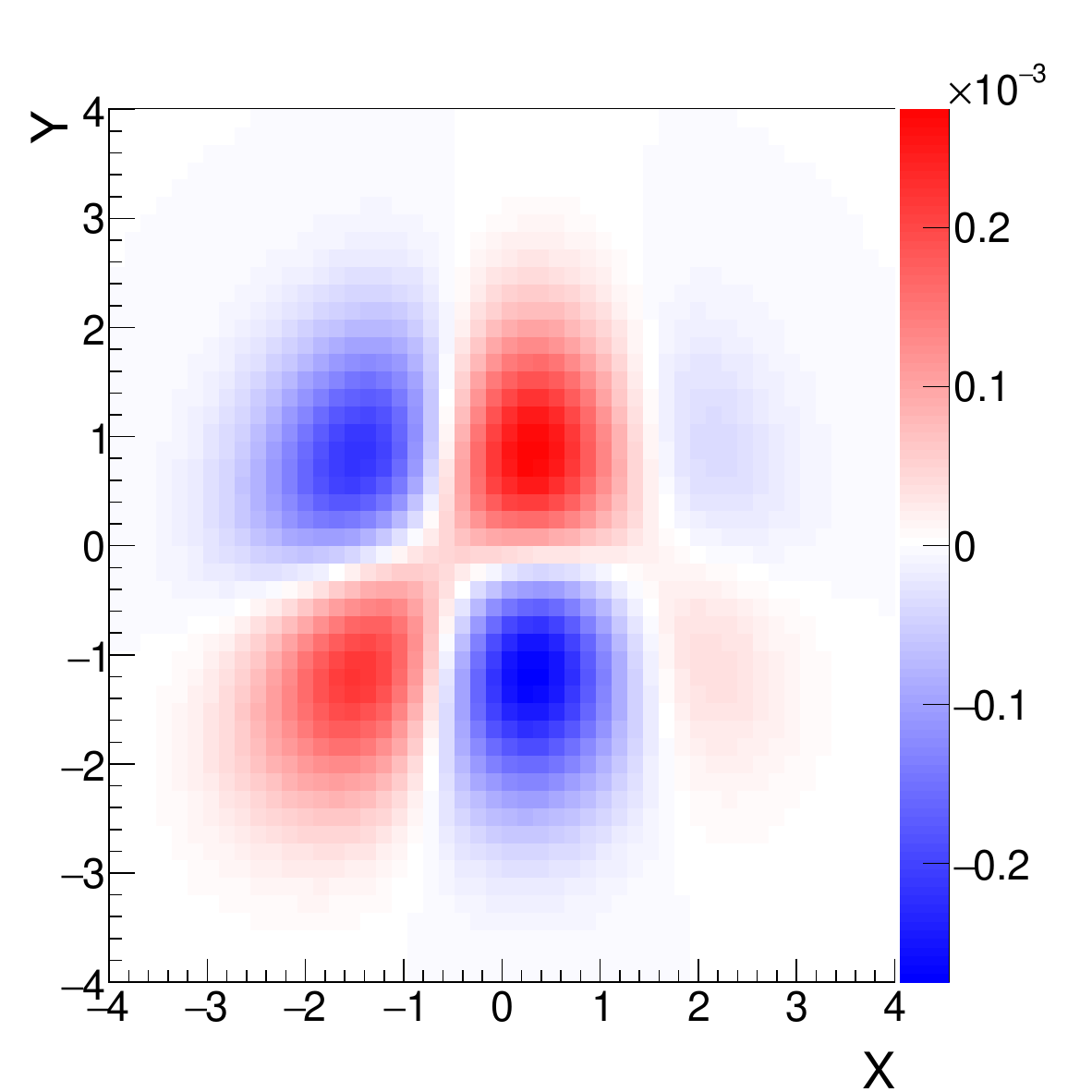}
    \caption{A synthetic example of two variables correlated in $y\propto x$ and $y \propto -y^2$. The joint probability $P(x,y)$ is shown on the top and $\Delta P(x,y)$ at the bottom. }
    \label{fig:syntestic-example-model}
\end{figure}

\begin{figure}[!htb]
    \centering
    \includegraphics[width=0.8\columnwidth,trim=0 0 0 10mm,clip]{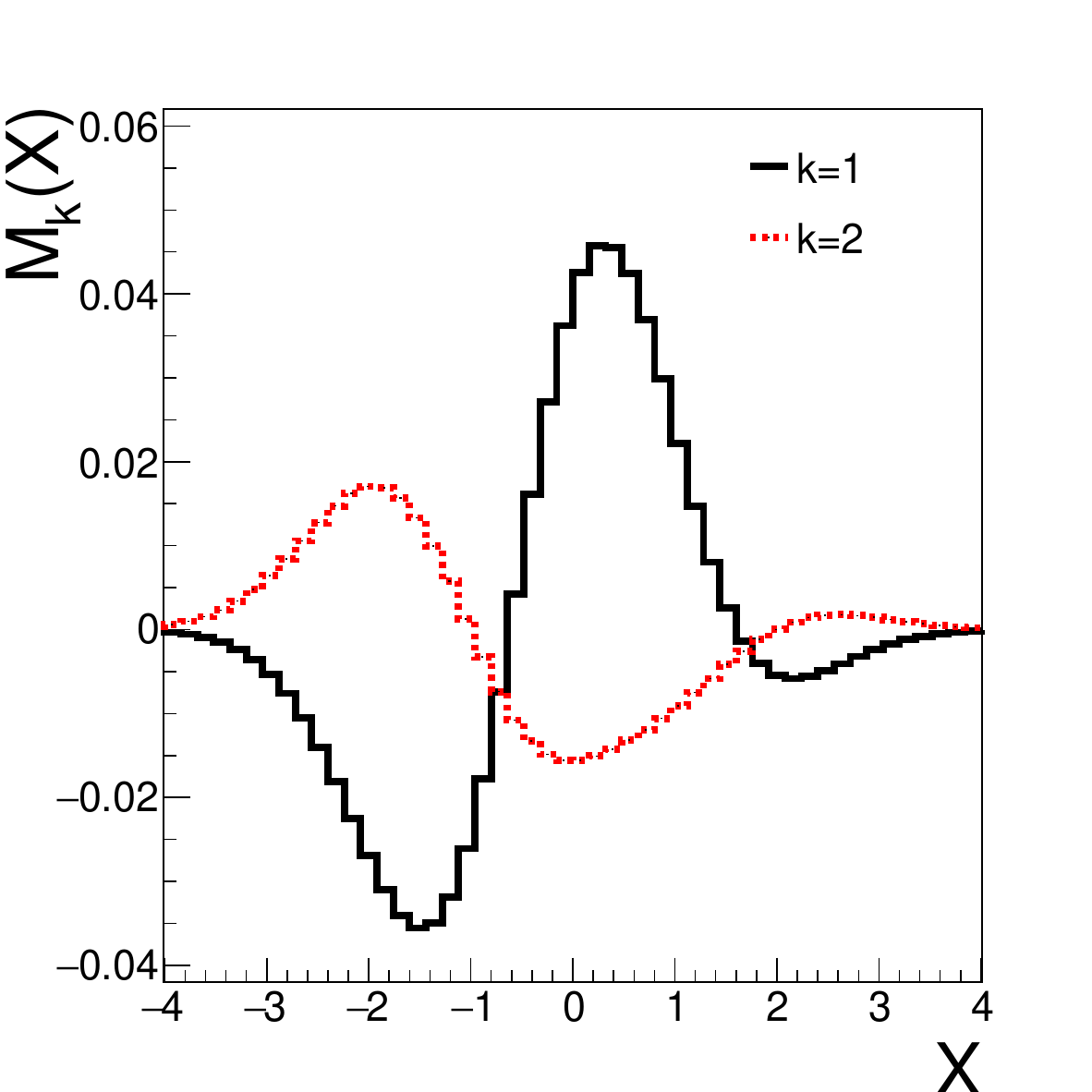}
    \caption{Profile moments $M_k(x)$  of $\Delta P(x,y)$ from Figure~\ref{fig:syntestic-example-model}. The lines show first and second moments. }
    \label{fig:syntestic-example-moments}
\end{figure}

Let $x$ and $y$ denote two random observables.
Their joint probability density is denoted by 
\begin{equation} 
P(x,y). 
\end{equation} 
If the observables are independent, the joint density factorizes as \begin{equation} 
P_{\mathrm{uncorr}}(x,y)=P_x(x)P_y(y), 
\end{equation} 
where $P_x(x)$ and $P_y(y)$ are the marginal distributions. 
The correlated component can therefore be isolated by subtracting the uncorrelated contribution,
\begin{equation}
\Delta P(x,y) = P(x,y)-P_x(x)P_y(y). 
\end{equation} 
A synthetic example where two variables with a positive linear ($y \propto x$) correlation and quadratic ($y\propto -y^2$) anti-correlation is shown in Figure.~\ref{fig:syntestic-example-model}.
The function $\Delta P(x,y)$ contains the complete information about correlations between the observables and vanishes identically in the absence of correlations. 
The covariance or Pearson coefficient is typically used to characterise the strength of the correlation. 
However, the dependence structure in this case is too complex to be fully characterised by covariance alone. 
Instead, the variation along each dimension can be readily quantified and used to characterise the underlying structures. For this purpose, we define
\begin{equation}
M_k(x) = \int dy \, y^k \Delta P(x,y).
\end{equation}
Hereafter, we refer to these quantities as {\it profile moments}. 
For the example correlation, shown in Figure~\ref{fig:syntestic-example-model} the first two profile moments are shown in Figure~\ref{fig:syntestic-example-moments}.
The first profile moment, $M_1(x)$, changes sign from negative to positive as $x$ increases, indicating a positive correlation between $y$ and $x$. The second profile moment, $M_2(x)$, exhibits the opposite trend, indicating a negative correlation between $y^2$ and $x$. In the synthetic example, the variances are set equal and the location parameters are set to zero. 

\subsection{Interpretation of profile moments}
The covariance $ \mathrm{cov}(x,y)=\int dx\,dy\,xy\,\Delta P(x,y) $ provides only a single projection of the correlation density $\Delta P(x,y)$. 
Consequently, distinct correlation structures may yield identical covariance, and localized positive and negative contributions can cancel in the integral. 
The profile moments retain additional information while preserving a compact representation.
They characterize how successive powers of $y$ contribute to the correlation structure at a given value of $x$. 
In particular, $M_1(x)$ represents the differential contribution to the covariance:
\begin{equation} 
\mathrm{cov}(x,y)=\int dx\,x\,M_1(x). 
\end{equation}
The second profile moment, $M_2(x)$, weights larger values of $|y|$ more strongly and is therefore sensitive to correlation structures that may not be visible in the covariance alone.
The higher-order moments probe progressively finer features of the correlation density.
The set $\{M_k(x)\}$ therefore forms a hierarchy of observables that extends the information carried by covariance and provides a compact characterization of multidimensional correlation structures.

\section{Observables}
\label{sec:observables}
The observables used to characterize azimuthal correlations and mean transverse momentum of the event are evaluated using three mutually exclusive subevents, $A$, $B$, and $C$, defined in distinct pseudorapidity ($\eta$) intervals to reduce self-correlations and suppress short-range non-flow contributions~\cite{Zhang:2021phk}. The selected $\eta$ ranges and transverse-momentum intervals for each subevent follow those commonly adopted in LHC measurements~\cite{ATLAS:2022dov,CMS:2024rvk}. Specifically, the subevents are defined as $\eta < -0.75$ (subevent $A$), $|\eta| < 0.5$ (subevent $B$), and $\eta > 0.75$ (subevent $C$). In addition, the analysis is restricted to charged particles with transverse momenta $p_T$ within a predefined low-$p_T$ interval between 0.3 and 2~GeV to focus on the region where such correlations will be associated to hydrodynamic evolution of QGP .

The event-wise mean transverse momentum is defined as 
\begin{equation} 
[p_T] = \frac{1}{N_B} \sum_{i \in B} p_{T,i}, 
\label{eq:mpt}
\end{equation} 
where the sum extends over particles belonging to subevent $B$. 
The analysis examines fluctuations in $[p_T]$ at fixed multiplicity, quantified by the deviation from the mean at that multiplicity: $[p_T] - \langle[p_T]\rangle$.
The anisotropic flow coefficient is calculated using particles from two independent subevents, $A$ and $C$, 
\begin{equation} 
Q_n^A = \frac{1}{N_A}\sum_{i\in A} e^{in\phi_i},\; Q_n^C = \frac{1}{N_B}\sum_{i\in C} e^{in\phi_i}. 
\label{eq:qvec}
\end{equation} 
where $N_A$ and $N_B$ denote the multiplicities of the corresponding subevents, $n$ is the order of azimuthal correlation ($n$=2 - elliptic, $n$=3 triangular, etc.).

The flow estimator is then 
\begin{equation} 
c_n\{2\} = Re (Q_n^A Q_n^{C\ast}), 
\label{eq:c2}
\end{equation}
where $Re$ denotes real part and the symbol $\{2\}$ highlights that it is obtained from pairs of particles.

\section{Simulation results}
\label{sec:results}

\subsection{MC generators}
In this work the MC data is used. The pp collisions were simulated using PYTHIA 8~\cite{SciPostPhysCodeb.8-r8.3, SciPostPhysCodeb.8},  event generator A14 NNPDF23LO tune, without the inclusion of advanced collective string effects such as rope hadronization or string shoving. Standard PYTHIA models particle production through a combination of hard and soft QCD processes, utilizing Multi-Parton Interactions (MPI), color reconnection (CR), and the conventional Lund string framework for non-perturbative hadronization. By employing this default setup, the simulation provides a critical non-thermal baseline for high-multiplicity events. 

In addition to the string-based baseline, p+p collisions are simulated using the EPOS-LHC~\cite{Pierog:2013ria} event generator. 
EPOS is built upon the Gribov-Regge multiple scattering formalism and uniquely utilizes a core-corona approach to model high-energy interactions. 
Conversely, the dilute outer regions, or "corona," fragment independently via standard string 

Both the PYTHIA and EPOS event samples ($1.8\cdot10^8$ events) were generated at a nucleon--nucleon centre-of-mass energy of $\sqrt{s_{NN}}=13.$~TeV to enable direct comparison with LHC measurements.

\subsection{Correlation distributions}
\begin{figure}[!htb]
    \centering
    \includegraphics[width=0.8\columnwidth]{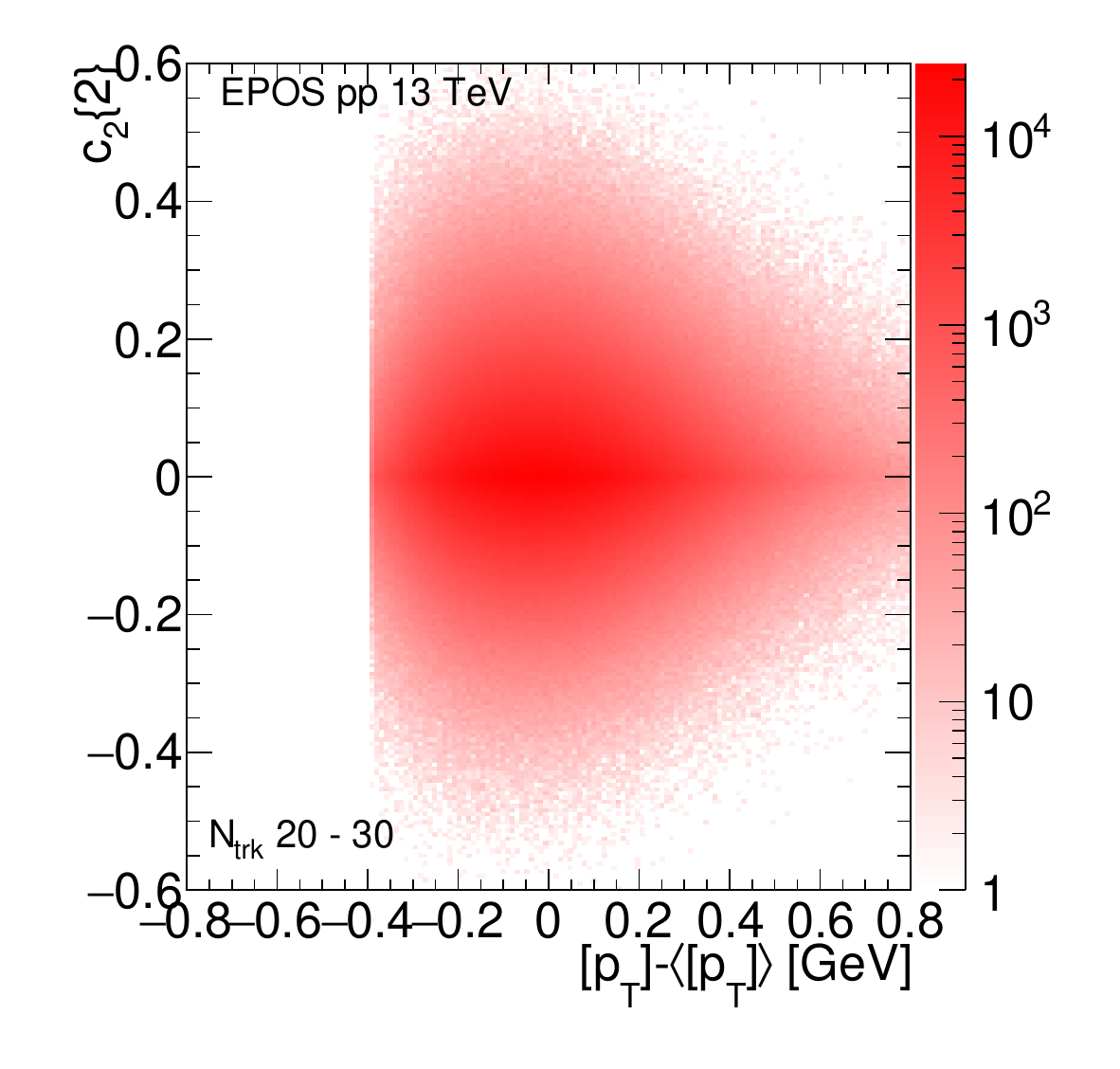}
    \includegraphics[width=0.8\columnwidth]{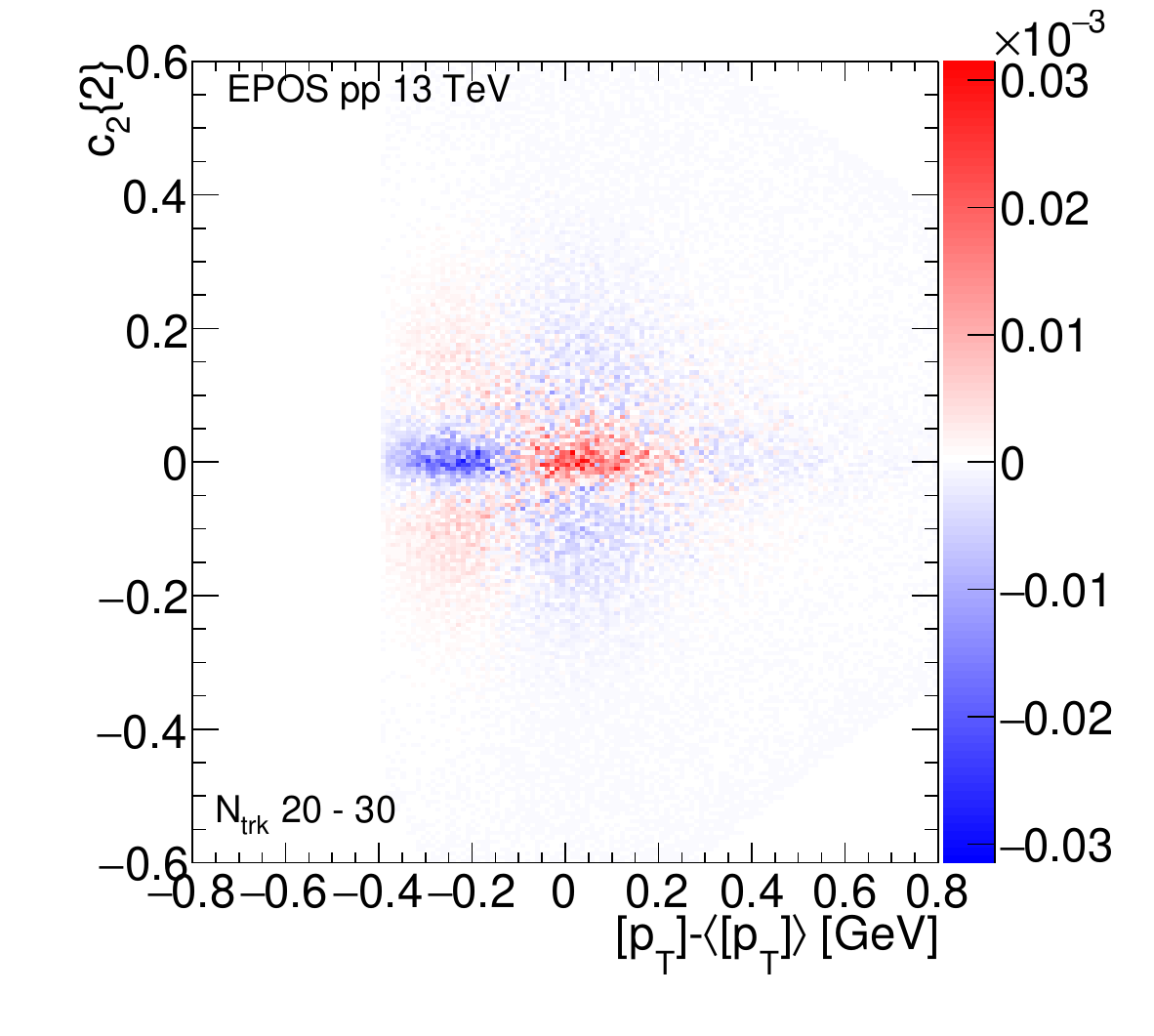}
    \caption{Joint distribution of $[p_t]-\langle[p_T]\rangle$ and $c_2\{2\}$ in proton–proton ($p+p$) collisions simulated with EPOS, shown before (top) and after (bottom) subtraction of the uncorrelated component. }
    \label{fig:epos-example}
\end{figure}

Figure~\ref{fig:epos-example} shows the joint distribution of $[p_t] -\langle[p_T]\rangle$ and $c_2\{2\}$ in p+p collision events simulated with the EPOS event generator. The selected events have a forward-region multiplicity of 20--30 of charged particles with $p_T>0.5$~GeV. Although no clear correlation is apparent in the joint distribution, subtracting the uncorrelated component reveals a nontrivial residual structure that is also shown in this Figure at the bottom. 
This structure is further studied through moments $M_k([p_t] -\langle[p_T]\rangle)$ for the second flow harmonic - ellipticity. 

\subsection{Extracted profile moments and evolution with event activity}
\begin{figure}[!htb]
    \centering
    \includegraphics[width=0.8\columnwidth]{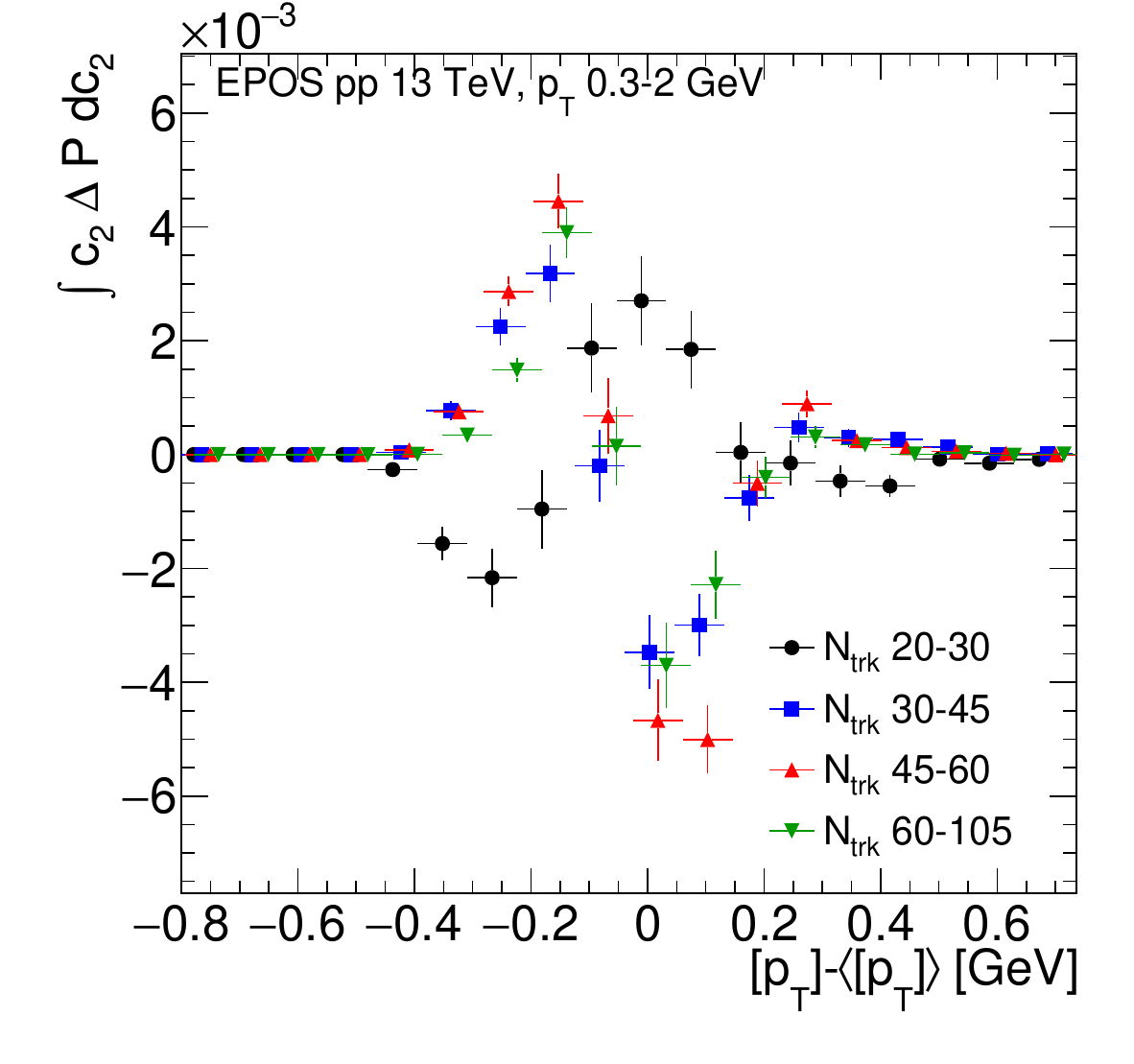}
    \includegraphics[width=0.8\columnwidth]{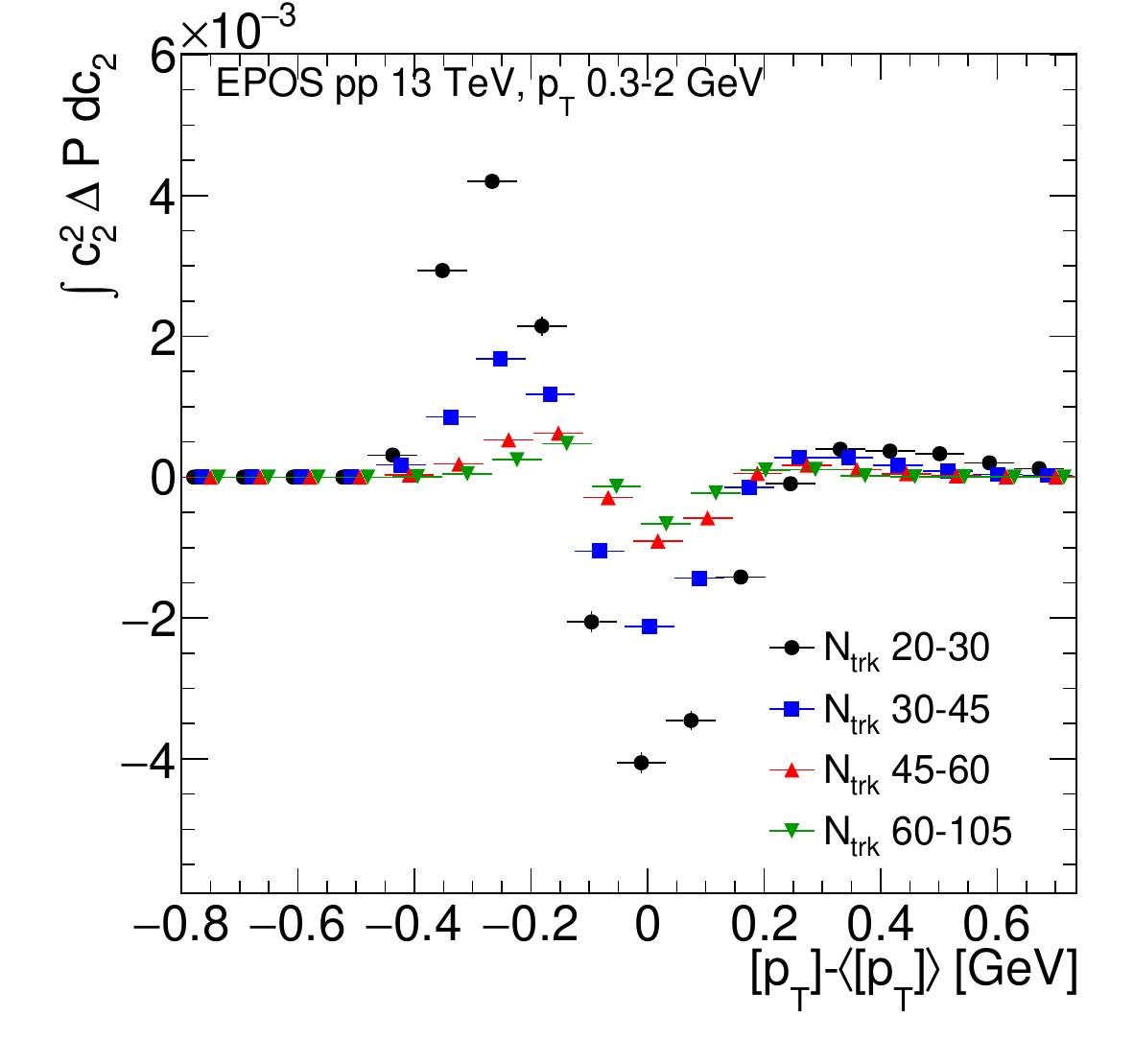}
    \caption{First $M_1$ (top) and second $M_2$ (bottom) profile moments in multiplicity intervals for $p+p$ collisions simulated with EPOS at a center-of-mass energy of $\sqrt{s}=13$~TeV. }
    \label{fig:epos-moments}
\end{figure}

\begin{figure}[!htb]
    \centering
    \includegraphics[width=0.8\columnwidth]{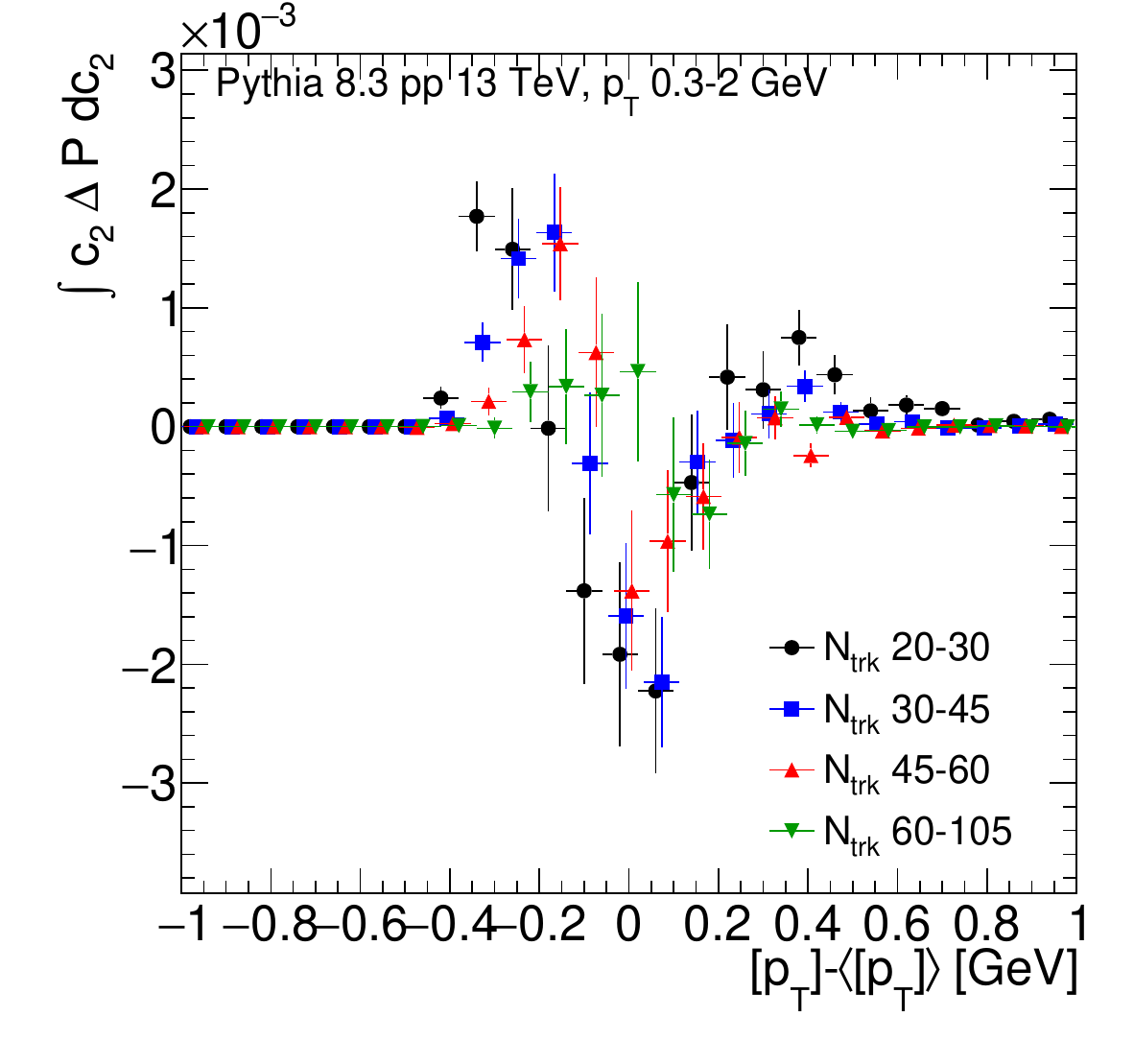}
    \includegraphics[width=0.8\columnwidth]{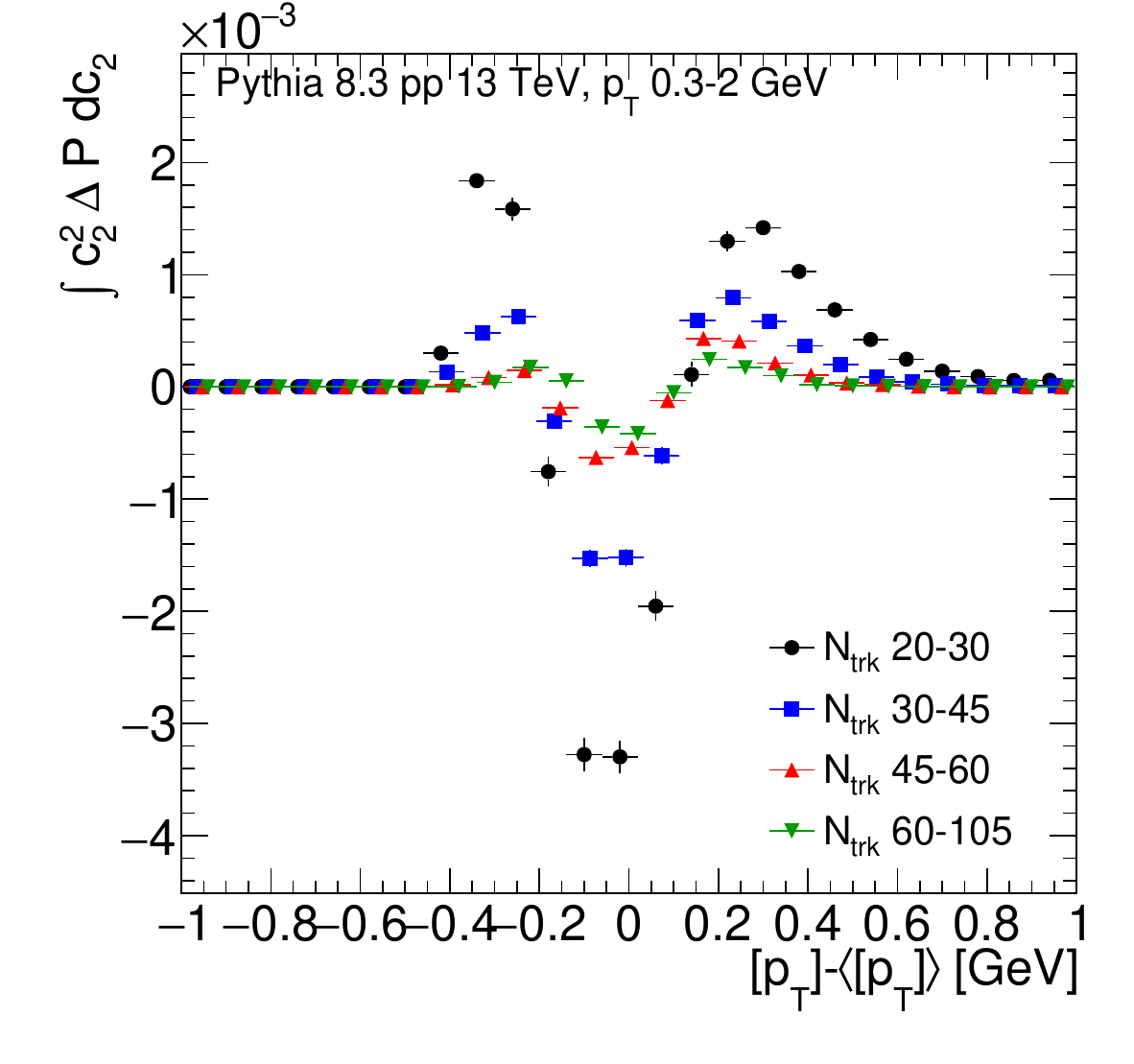}
    \caption{First $M_1$ (top) and second $M_2$ (bottom) profile moments in multiplicity intervals for $p+p$ collisions simulated with Pythia at a center-of-mass energy of $\sqrt{s}=13$~TeV. }
    \label{fig:pythia-moments}
\end{figure}

Figure~\ref{fig:epos-moments} shows the profile moments $M_1$ and $M_2$ calculated for EPOS-generated events in different multiplicity intervals. The first moment $M_1$, which is directly related to the covariance, changes monotonicity behaviour between the 20–30 and 30–45 multiplicity intervals. Its magnitude remains unchanged at higher multiplicities. In contrast, the second profile moment $M_2$, which reflects the correlation between flow fluctuations and $[p_T]$, retains the same sign indicating anticorrelation across the studied intervals but exhibits a non-trivial dependence on multiplicity.
Figure~\ref{fig:pythia-moments} shows the same profile moments for events generated with PYTHIA. The first profile moment, $M_1$, does not change the monotonicity sequence over the multiplicity range studied. As in EPOS, its magnitude is approximately independent of multiplicity, and its sequence of sign changes indicates an anti-correlation. The second moment exhibits a similar multiplicity dependence to that observed in EPOS, but its magnitude is approximately half as large.

\subsection{Experimental considerations}
Charged particles are reconstructed as tracks with an efficiency $\epsilon$ that depends on their transverse momentum $p_T$ and pseudorapidity $\eta$, and may also depend on the azimuthal angle $\phi$ if the detector response is azimuthally non-uniform. At fixed reconstruction efficiency, the number of tracks lost can be modelled by a binomial distribution. To correct the charged-particle yield for these losses, each reconstructed track is assigned a weight equal to the inverse of the efficiency evaluated at its kinematics. Although this procedure corrects the yield, it does not necessarily recover the correlations under study. This section examines how the intrinsic inefficiency and weighting aiming at recovering from it affects these correlations.

\begin{figure}[!htb]
    \centering
    \includegraphics[width=0.8\columnwidth]{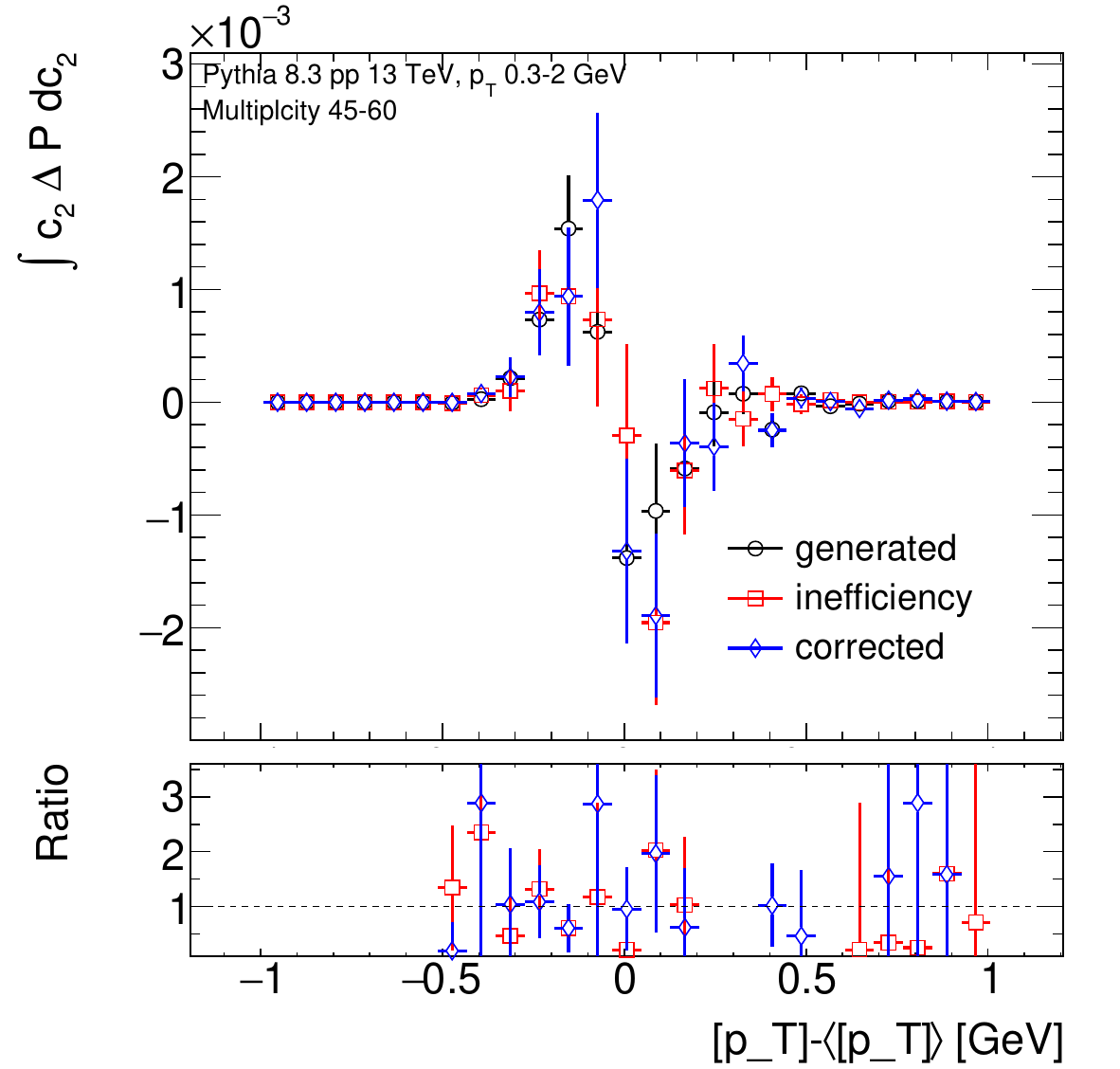}
    \includegraphics[width=0.8\columnwidth]{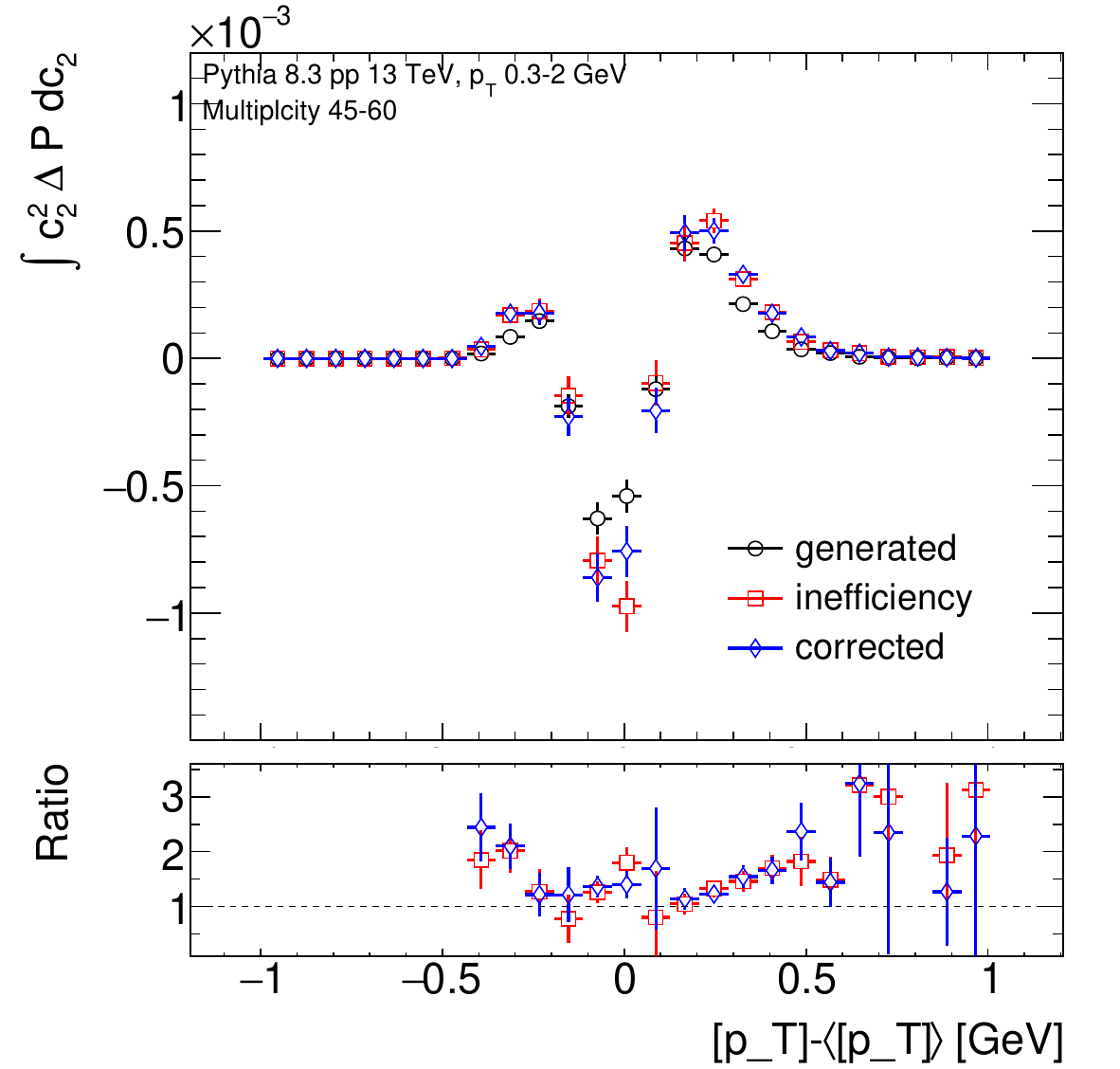}    
    \caption{Comparison of profile moments $M_1$ $M_2$ obtained with all charged particles, particle tracks and particle tracks corrected for inefficiency.   }
    \label{fig:experimental-eff}
\end{figure}

In Eqs.~\ref{eq:mpt} and~\ref{eq:qvec}, each track contribution to a sum is multiplied by its weight $w=1/\epsilon$, and the corresponding normalization is replaced by the sum of the weights of the contributing tracks.
Figure~\ref{fig:experimental-eff} shows the impact of the inefficiency and how the correction by a weight impacts it. The efficiency profile used was modelled after those reported by the ATLAS experiment in Ref.~\cite{STDM-2015-02}. That is, a smooth function of $p_T$ and step function in $\eta$ are used. 
Figure~\ref{fig:experimental-eff} compares $M_1$ and $M_2$ after experimental effects are incorporated into the Pythia simulation. No qualitative differences are observed, and the results agree within uncertainties, suggesting slightly higher absolute values.
 
\section{Summary and conclusions}
\label{sec:summary}
We present a method for characterizing correlations between the event-wise mean transverse momentum and flow in heavy-ion collisions. The method involves constructing a correlation distribution, subtracting its factorizable component, and computing partial integrals along a selected variable, the profile moments $M_k$. Here, the integration variable is $c_2\{2\}$. In EPOS simulations, the profile moments monotonicity sequence is indicative of covariance change from positive to negative as a function of growing event multiplicity. No such sign change is observed in PYTHIA simulations, in which the correlations are generally weaker. Higher-order profile moments reveal additional structure and further distinguish the two models. We also examine practical considerations for applying the method to experimental data.

Future studies should test whether the observed sign change also occurs in models that incorporate a collective evolution phase in small collision systems and assess whether the magnitude and structure of the correlations are consistent across models. The analysis can also be extended to other collision systems and to higher-order flow harmonics, particularly in ultracentral collisions of heavy ions where there are non-trivial correlations. Further work is needed to determine how correlations generated during the initial stage of the collision contribute to the measured observables.

\section*{Acknowledgements}
The author is grateful to Piotr Bożek for a helpful discussion on this subject. 
This work was partly supported by the National Science Centre (NCN) of Poland under research project UMO-2023/51/B/ST2/00920 and partly supported by the Polish Ministry of Science and Higher Education project no. 2022/WK/08.

\section*{Declaration of generative AI and AI-assisted technologies in the manuscript preparation process.}
During the preparation of this work, the author used ChatGTP and Writefull for linguistic editing,
including improvements to grammar, style, and clarity. After using this tool/service, the author reviewed and edited the content as needed and takes full responsibility for the content of the published article.
\bibliographystyle{unsrt}
\bibliography{main}

\end{document}